# Emergence of ultrashort nanoscale spin-wave fronts in antiferromagnets

P.K. Kim[1*], J. Groefsema[1], M.B. Strugatsky[2], S.V. Yagupov[2], B.A. Ivanov[1], A.V. Kimel[1] and D. Afanasiev[1*]

*[1]Radboud University, Institute for Molecules and Materials; 6525 AJ Nijmegen, Netherlands.*

*[2]Physics and Technology Institute, V.I. Vernadsky Crimean Federal University; 295007 Simferopol, Crimea.*

*Correspondence to: peter.kim@ru.nl, d.afanasiev@science.ru.nl

## Abstract

Whether spintronics and magnonics can reach terabit-per-second (Tb/s) data processing rates hinges, in part, on our understanding of how picosecond spin-wave pulses propagate through magnetic media. Antiferromagnets are particularly promising platforms in this regard because their spin-wave dispersion can become nearly linear over a broad frequency range. Consequently, different spectral components of an ultrashort spin-wave pulse can propagate with nearly identical group velocities, preserving the pulse duration and amplitude over macroscopic distances. Yet, how ultrashort broadband spin-wave pulses evolve when propagating over long distances remains largely unexplored. Here, we investigate the propagation of optically generated coherent ultrashort spin pulses in antiferromagnetic $FeBO_3$ over distances exceeding 15 μm and show that the wavepacket separates into two distinct contributions: a dispersive progressively broadening low-frequency tail and a nearly nondispersive high-frequency front that propagates with little change in shape. The latter forms a highly localized pulse with a duration of approximately 5 ps and a spatial extent below 100 nm, propagating at about 14 km/s with an estimated peak power exceeding 6 mW. Just as ultrashort optical pulses laid the foundations for nonlinear photonics, picosecond spin pulses could open new frontiers in nonlinear magnonics, paving the way for novel approaches to wave-based computing.

# Introduction

A key challenge in transmitting short pulses over long distances in any medium arises from their inherently broad frequency spectra. In dispersive media, spectral components travel at different group velocities, leading to pulse broadening and distortion. This effect, extensively studied for femtosecond pulses in optical fibers[2,3], also limits terahertz (THz) spintronics[4] and magnonics[5-7], where dispersion restricts the distance over which ultrashort spin pulses can propagate without significant attenuation and distortion[8]. Unlike optical pulses, which consist of electromagnetic waves, spin pulses are carried by spin-waves, i.e. magnons, with much shorter wavelengths, making their propagation more susceptible to the effects of dispersion. Indeed, while distortions of nanosecond optical pulses propagating over 10 μm are negligible, spin-wave pulses in conventional ferromagnetic media can undergo several-fold broadening and attenuation over the same distance[9,10], with these effects becoming increasingly pronounced as pulse durations shorten and bandwidths increase. Although nonlinear spin-wave interactions in ferromagnets can counteract dispersion through soliton formation[11,12], they require large excitation amplitudes and remain on nanosecond timescales. The trade-off between pulse duration and its propagation therefore remains a key obstacle for ultrafast magnonics and spintronics[8,13].

Antiferromagnets[7] offer a natural platform to realize intrinsically nondispersive propagation of ultrashort spin-wave pulses over long distances. In the absence of magnetic anisotropy, their spin-wave dispersion relation, $\omega(k)$, describing the dependence of spin-wave frequency $\omega$ on wavevector $k$, becomes linear over a broad frequency range[14]. In this limit, all the spectral components of the spin-wave pulse propagate together at the same group velocity $v_{\mathrm{g}} = \partial\omega/\partial k$, preserving its spatial and temporal profile, much like a light pulse propagating in vacuum. In most antiferromagnets, however, magnetic anisotropy, enhanced by the strong exchange interaction, opens a large magnon gap $\omega_0$ (0.1–1 THz)[15]. Although the gap can facilitate ultrafast spin switching[16,17], it also bends the dispersion away from linearity at low wavevectors ($k \simeq 0$), introducing group velocity dispersion and limiting the frequency bandwidth over which propagation remains nondispersive (Fig. 1a). Despite growing interest in antiferromagnetic spin-wave transport, experimental studies have focused primarily on the diffusive transport of incoherent magnons[18], evanescent spin-wave modes[19] and long-wavelength hybrid magnon-polaritons[20-23]. Optical generation of broadband coherent magnons, including short-wavelength modes approaching the exchange-dominated regime, has also been demonstrated[24-27]. However, these experiments have not resolved their real-space propagation, leaving the potential of the long-distance transport of coherent spin-wave pulses in the nondispersive regime unexplored.

Here, we exploit the exceptionally small magnon gap of antiferromagnetic $FeBO_3$, which shifts the crossover to a nearly linear dispersion closer to the Brillouin-zone center, allowing a larger fraction of the spin-wave spectrum to fall within the nearly nondispersive regime and form a broadband, ultrashort spin-wave pulse. Using a sub-picosecond UV laser pulse to impulsively excite spins within a thin surface layer of $FeBO_3$, we launch a spin-wave pulse and track its spatio-temporal evolution over distances exceeding 15 μm. We reveal that the spin-wave pulse splits into two distinct components: a nondispersive, ballistic leading edge that retains its temporal profile, with a duration of less than 10 ps, and a progressively broadening dispersive tail, see Fig. 1b. Finally, using two temporally separated laser pulses, we demonstrate active control over the spin-wave pulse by selectively suppressing the dispersive low-frequency contribution and shifting the spectral weight into the nondispersive regime.

## Spin waves and spin-wave pulses in antiferromagnetic $FeBO_3$

Iron borate ($FeBO_3$) is an antiferromagnetic insulator with a high Néel temperature ($T_{\mathrm{N}} = 348$ K) and weak ferromagnetism arising from the Dzyaloshinskii–Moriya interaction (DMI), which slightly cants the otherwise antiparallel $Fe^{3+}$ spins and produces a net magnetization[28] (see Supplementary Information S1). The strong exchange interaction gives rise to high spin-wave propagation velocities[29], while the weak ferromagnetic canting provides a strong magneto-optical response[30]. Furthermore, the extremely weak in-plane magnetic anisotropy of $FeBO_3$ renders the spin system almost rotationally invariant within the (001) basal plane, giving rise to a nearly gapless, Goldstone-like quasi-ferromagnetic (q-FM) spin-wave branch[31]. Magneto-elastic coupling[32] gives rise to a small, temperature-dependent residual gap in this branch, reaching approximately 15 GHz at low temperatures[33]. The resulting spin-wave dispersion near $k = 0$ takes the form:

$$\omega(k) = \sqrt{\omega_0^2 + (v_0 k)^2}. \tag{1}$$

Here, $\omega_0$ is the q-FM gap and $v_0$ is the limiting spin-wave velocity[29,31]. At small wavenumbers $k \ll \omega_0/v_0$, the gap gives rise to quadratic dispersion, whereas at larger wavenumbers $k \gg \omega_0/v_0$ the dispersion approaches a linear form, with the group velocity $v_{\mathrm{g}}$ tending towards a frequency-independent value of $v_0$.

We excite the antiferromagnetic spin-wave pulses in a thin ($d$=5.4 µm) slab of $FeBO_3$ using a femtosecond UV pulse with a photon energy of $h\nu_{\mathrm{pump}} = 3.54$ eV, above the optical bandgap. As in many transition-metal oxides, the optical gap in $FeBO_3$ is associated with charge-transfer transitions, excitations of which have been shown to perturb the antiferromagnetic spin order and launch coherent spin-waves[14,25,26,34]. The short optical penetration depth ($\delta_{pump} \approx 35\ \mathrm{nm}$) confines the spin excitation to a thin surface layer (see Supplementary Information S2), providing a broad wavevector bandwidth of $\Delta k_{sw} \approx 2\pi/\delta_{pump} = 182\ \mathrm{rad} \cdot \mathrm{\mu m}^{-1}$. Although the absorption driven excitation profile favors low-wavevector modes[24], the small magnon gap in $FeBO_3$ enables a significant fraction of the excited spectrum to extend into the exchange-dominated, linear regime, enabling the simultaneous excitation of spin waves in the strongly dispersive and nearly nondispersive regimes. To track spin-wave pulse propagation, we measure the time-resolved polarization rotation of the probe $\Delta\theta$ due to the magneto-optical Kerr effect (MOKE) at both crystal surfaces.

## Long-distance propagation of the spin-wave pulse in $FeBO_3$

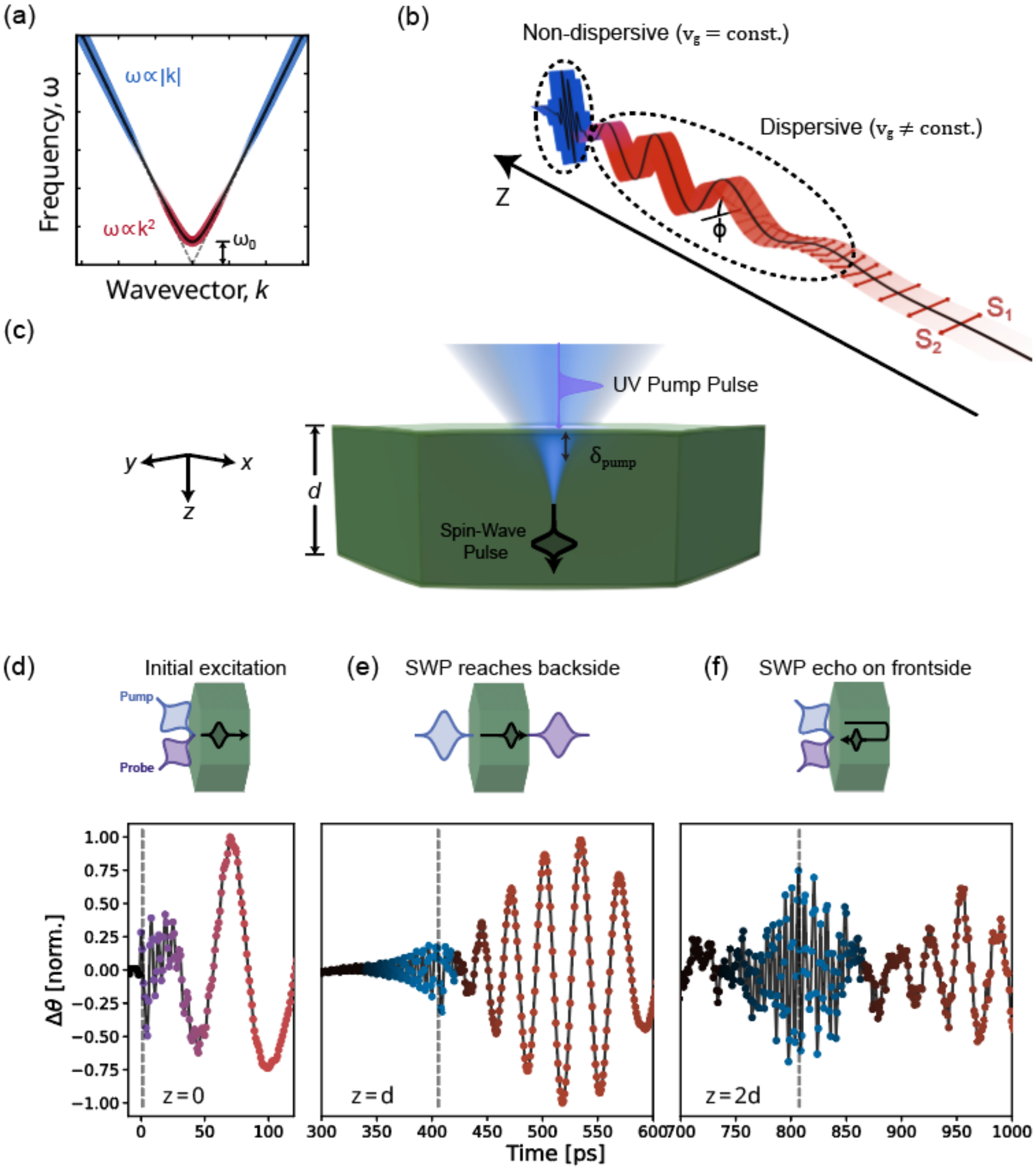

**Figure 1 | Excitation and nonlocal detection of spin-wave pulse. (a)** Characteristic spin-wave dispersion in antiferromagnets. The blue and red regions indicate the linear, nondispersive and quadratic, strongly dispersive regimes, respectively. $\omega_0$ is the spin-wave gap. **(b)** Schematic illustration of spin-wave pulse (SWP) propagation in an antiferromagnet along the z-coordinate, showing the separation into a high-frequency front and a dispersive low-frequency tail. The antiparallel arrows indicate antiferromagnetically coupled magnetic sublattices $\mathbf{S}_1$ and $\mathbf{S}_2$, and $\phi$ is the spin-deflection angle of the excited spin waves. **(c)** Schematic of optical excitation of spins in antiferromagnetic $FeBO_3$. An above-bandgap femtosecond laser pulse is absorbed within a near-surface layer $\delta_{pump}$, generating a spin-wave pulse (black waveform) that propagates into the crystal with thickness $d$. **(d-f)** Normalized time-resolved polarization rotation of the probe, $\Delta\theta$, due to the magneto-optical Kerr effect, measuring the spin-wave pulse at successive stages of its propagation: **(d)** initial excitation at the front surface, showing the detection of uniform ($k = 0$) and finite-wavevector ($k \neq 0$) spin-wave modes at frequencies 15 GHz and 185 GHz, respectively; **(e)** arrival of the pulse at the back surface after traversing the crystal; **(f)** spin-wave pulse returning to the front surface after a second traversal. The vertical dashed line marks the times at which the spin-wave pulse front traverses the sample, with a time-of-flight (TOF) $\Delta t_{\mathrm{TOF}} = d/v_{\mathrm{P}} \approx 400$ ps per traversal, where $d$ is the sample thickness and $v_{\mathrm{P}}$ is the propagation velocity. Insets illustrate the pump–probe geometries used in the measurements, with the pump incident on the front surface and the probe accessing either the front (d,f) or back (e) surface of the sample.

We begin by probing the front surface, where the optical pump is absorbed (Fig. 1d). At $T = 10$ K, following optical excitation ($t = 0$ ps), we observe coherent oscillations at the q-FM resonance frequency $f_0 = {}^{\omega_0}/_{2\pi} = 15$ GHz, indicating excitation of the spatially uniform ($k \simeq 0$) mode. The time-resolved signal also reveals a higher-frequency component centered at 185 GHz, corresponding to a finite-$k$ spin-wave mode with $k_{sw} \approx 2 \cdot k_{probe} = 80 \text{ rad} \cdot \mu\text{m}^{-1}$ at a probe wavelength of $\lambda_{probe} = 385$ nm. This mode is accessed by MOKE, which in the reflection geometry acts as a wavevector-selective magneto-optical analog of time-domain Brillouin scattering (TDBS), originally used to detect propagating acoustic waves[35] and recently extended to spin-waves[14,24-27] (see Supplementary Information S5 and S7 for details). The coexistence of these low- and high-frequency components demonstrates the broad spectral bandwidth of the excited spin dynamics, necessary for the formation of an ultrashort spin-wave pulse.

To probe the evolution of the ultrashort spin-wave pulse along its propagation, we measure the MOKE dynamics at the crystal face opposite the pumped surface using a strongly absorbing, surface-sensitive probe at $\lambda_{\text{probe}} = 385$ nm (Fig. 1e). Its short penetration depth, $\delta_{\text{probe}} \approx 81$ nm, enables broadband detection of spin-wave modes across a wide wavevector range, $\Delta k_{sw} \sim 2\pi/\delta_{probe} = 78 \text{ rad} \cdot \mu\text{m}^{-1}$ at each surface of the crystal (see Supplementary Information S7). Although the spin-waves are absent immediately after optical excitation ($t = 0\ ps$) due to the backside probing experimental geometry, a large-amplitude, pulse-like excitation emerges after $\Delta t_{\text{TOF}} \approx 400$ ps. Taking the arrival time of this spin-wave pulse as the time-of-flight across the crystal yields a propagation velocity of $v_{\text{P}} = d/\Delta t_{\text{TOF}} = 13.7$ km/s, in good agreement with the limiting spin-wave group velocity, $v_0$[36]. In this geometry, we also observe an acoustic strain-wave pulse arriving at the back surface at a later time, $\Delta t_{\text{TOF}} = 670$ ps, consistent with propagation at the longitudinal sound velocity, $v_{\text{LA}} = d/\Delta t_{\text{TOF}} = 8.1$ km/s [29,31,37]. Its substantially later arrival time clearly distinguishes the acoustic contribution from the spin waves propagating at supersonic velocities (Supplementary Information S3).

Remarkably, the optically generated spin-wave pulse reflects from the back surface and survives repeated traversals across the crystal, producing a cascade of echoes at the front and back surfaces. These echoes are separated by equal time intervals, at times $\Delta t_{\text{i}} = i \cdot \Delta t_{\text{SWP}}$ ($i = 1, 2, 3, \ldots$), where $\Delta t_{SWP} \approx 400$ ps, revealing the ballistic propagation of the spin-wave pulse. Figure 1f shows the echo detected at the front surface, with a third pass through the crystal also resolved in Supplementary Information S4. Despite the substantial amplitude reduction upon each reflection, the echoes correspond to a total propagation distance exceeding 15 μm, demonstrating long-range propagation of a spin-wave pulse.

# Nondispersive and dispersive propagation regimes of spin pulses

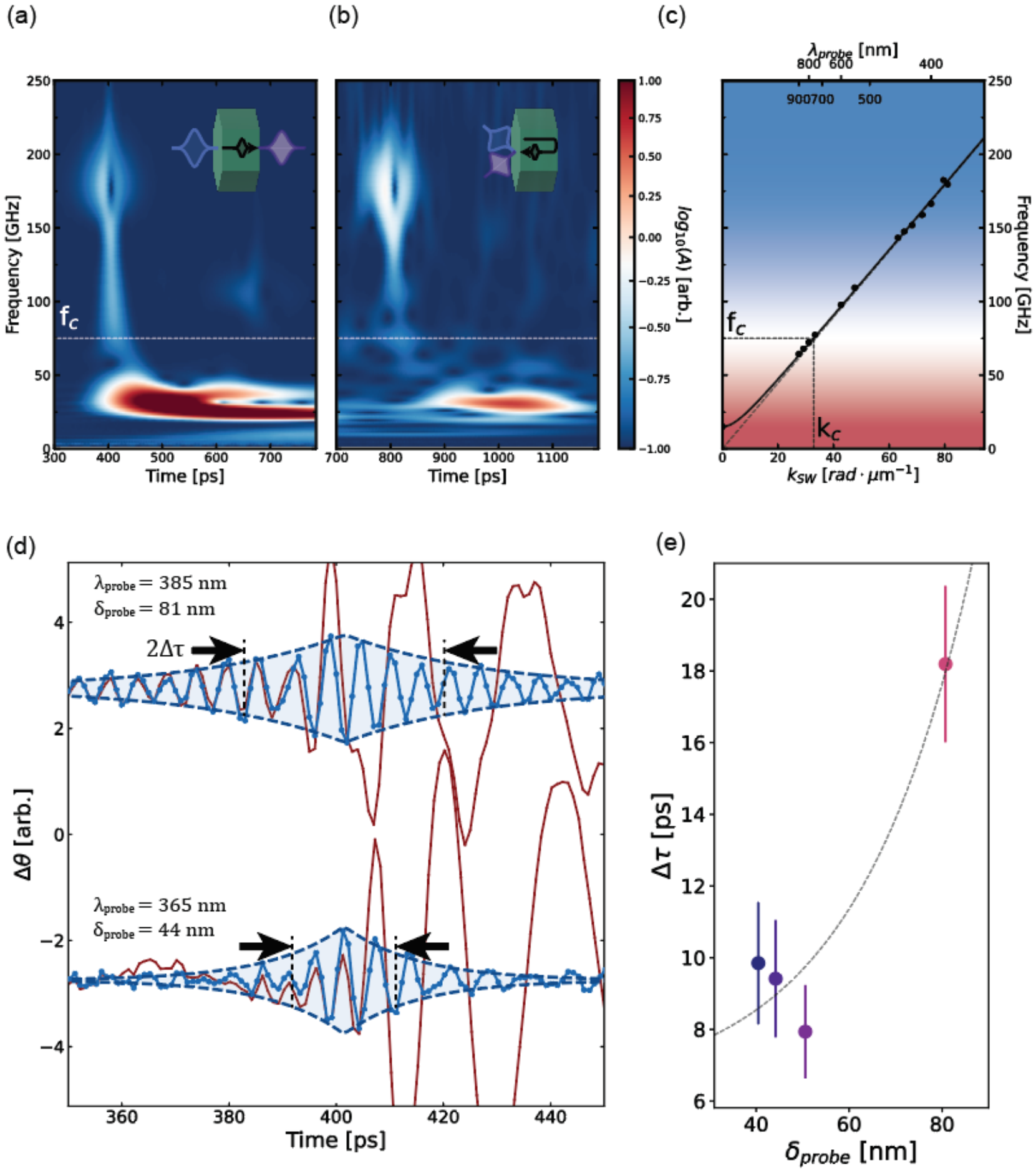

**Figure 2 | Spectral and temporal evolution of propagating spin-wave pulse. (a-b)** Time-frequency spectrograms showing the distribution of the spectral amplitude, $A(f,t)$, of the normalized magneto-optical signals measured after (a) one and (b) two traversals of the crystal. Insets show the corresponding experimental configurations, with the blue, purple and black pulses representing the optical pump, optical probe and propagating spin-wave pulse within the crystal, respectively. The amplitude of the signal is normalized to that of the pulse front arriving at approximately $\Delta t_1 \approx 400$ ps and $\Delta t_2 \approx 800$ ps, respectively. Horizontal lines in (a) indicate the characteristic frequency $f_c$ = 75 GHz separating the nearly nondispersive and dispersive regimes. **(c)** Experimentally measured spin-wave dispersion $f(k_{sw})$. The blue and red shaded regions indicate the nearly linear regime with negligible dispersive broadening above $f_c$, and the quadratic regime with strong dispersive broadening below $f_c$ , respectively. The data are fit to Eq. 1 (solid line), yielding a limiting spin-wave velocity of $v_0 = 14.1$ km/s. **(d)** Magneto-optical detection of the spin-wave pulse at the back surface using probe pulses at wavelengths $\lambda_{probe} = 385$ nm (top) and $\lambda_{probe} = 365$ nm (bottom), corresponding to different optical penetration depths $\delta_{probe}$. The blue traces and shading highlight the ballistic, nondispersive front, isolated by high-pass filtering the magneto-optical signal and fit with a two-sided exponential. Arrows indicate the full width at half-maximum (FWHM) of the fit, $2\Delta\tau$, which progressively decreases with decreasing probe penetration depth. **(e)** Probe penetration depth dependence of the temporal duration, $\Delta\tau$, of the high-frequency front extracted from (d). As the magneto-optical measurement contains contributions from both the forward propagating and the reflected spin-wave pulse, we take the pulse duration to be half the measured FWHM. This yields an upper bound of $\Delta\tau < 8$ ps for the spin-wave pulse duration. The dotted line is a guide to the eye.

Having established long-distance propagation of the optically excited spin-wave pulse, we next investigate its temporal evolution. Figures 2a-b show time-frequency spectrograms of the MOKE signal, $A(f,t)$, after one and two successive passes through the antiferromagnetic crystal, respectively, obtained by taking a continuous wavelet transform of the time-domain signal[38] (see Supplementary Information S6 for details on analysis). The spectrograms reveal two clearly distinct spectral regimes, corresponding to high- and low-frequency components of the pulse. The high-frequency contributions form a broad spectral continuum ($\Delta f_{\text{high}} > 100$ GHz) peaking at $f_{\text{high}} \approx 185$ GHz, that simultaneously arrives within a narrow time window of less than 40 ps, constituting a well-defined pulse front. In contrast, the low-frequency component, centered at $f_{\text{low}} \approx 30$ GHz, is significantly narrower in bandwidth ($\Delta f_{\text{low}} < 10$ GHz) and forms an extended tail. Comparing the two passes in Fig. 2a and Fig. 2b, the high-frequency front maintains an arrival time $\Delta t_{\text{i}}$ set by the limiting spin-wave group velocity $v_0$, whereas the low-frequency components progressively lag behind, widening the temporal separation between the two with each pass.

We compare these contrasting frequency regimes to the spin-wave dispersion, experimentally mapped across the pulse bandwidth by time-resolved MOKE using different probe wavelengths to access different $k_{\text{sw}}$, see Fig. 2c (for details of the measurement see Supplementary Information S5). The dispersion is well described by Eq. 1, yielding a limiting group velocity of $v_0 = 14.1$ km/s, in close agreement with the velocity obtained from time-of-flight measurements. This dispersion elucidates the two distinct propagation behaviors observed in the spin-wave pulse dynamics. The high-frequency components occupy the nearly linear regime, where the group velocity approaches $v_0$ and becomes nearly constant, allowing these spectral components to propagate together and simultaneously arrive within a narrow time window. In contrast, the low-frequency components correspond to the approximately quadratic part of the dispersion, where the group velocity varies strongly with the frequency, leading to the elongated, chirped tail. We define the crossover frequency $f_c \simeq 75$ GHz, qualitatively marking the onset of the genuinely nondispersive regime of spin-wave propagation. This frequency corresponds to a group velocity of approximately 98% of the limiting velocity $v_0$, according to Eq. 1. Owing to the unusually small magnon gap in $FeBO_3$, this crossover occurs at sufficiently low frequencies for a substantial fraction of the excited spin-wave spectrum to fall within the nearly linear regime.

The dispersion crossover results in the peculiar shape of the propagating spin-wave pulse – a high-frequency leading edge followed by an extended low-frequency tail. Figure 2d shows that the observed duration of the leading front is broadened by the finite probe penetration depth, whereas the tail remains largely insensitive to it. This contrast reflects the different spatial scales of the two pulse components: the front is dominated by short-wavelength modes, while the tail is composed primarily of long-wavelength modes. Extrapolating the probe penetration-depth dependence yields an intrinsic duration of less than 8 ps for the leading front (Fig. 2e), corresponding to a spatial extent of $\Delta z_{\text{SWP}} \sim v_0 \Delta t_{\text{SWP}} \simeq 110$ nm. Remarkably, this spatial extent is of the same order as the characteristic depth of the initial excitation $\delta_{pump}$, suggesting that the leading front retains a spatial fingerprint of the initial excitation even after propagating over distances two orders of magnitude larger.

The leading front not only largely retains its nanoscale spatial extent but also preserves a substantial fraction of its amplitude during propagation. This becomes particularly evident when comparing the relative amplitudes of the ultrashort front and the extended low-frequency tail. After the first traversal of the crystal, the tail exceeds the front in amplitude by more than a factor of five (see Fig. 1e), reflecting the dominance of the dispersive low-frequency contribution in the spectrum of the initially excited spin-wave pulse. However, after the subsequent traversal, their amplitudes become nearly equal (see Fig. 1f), revealing the remarkably weak temporal broadening of the high-frequency front over large propagation distances, in sharp contrast to the dispersive tail.

## Spatio-temporal reconstruction of the spin pulse

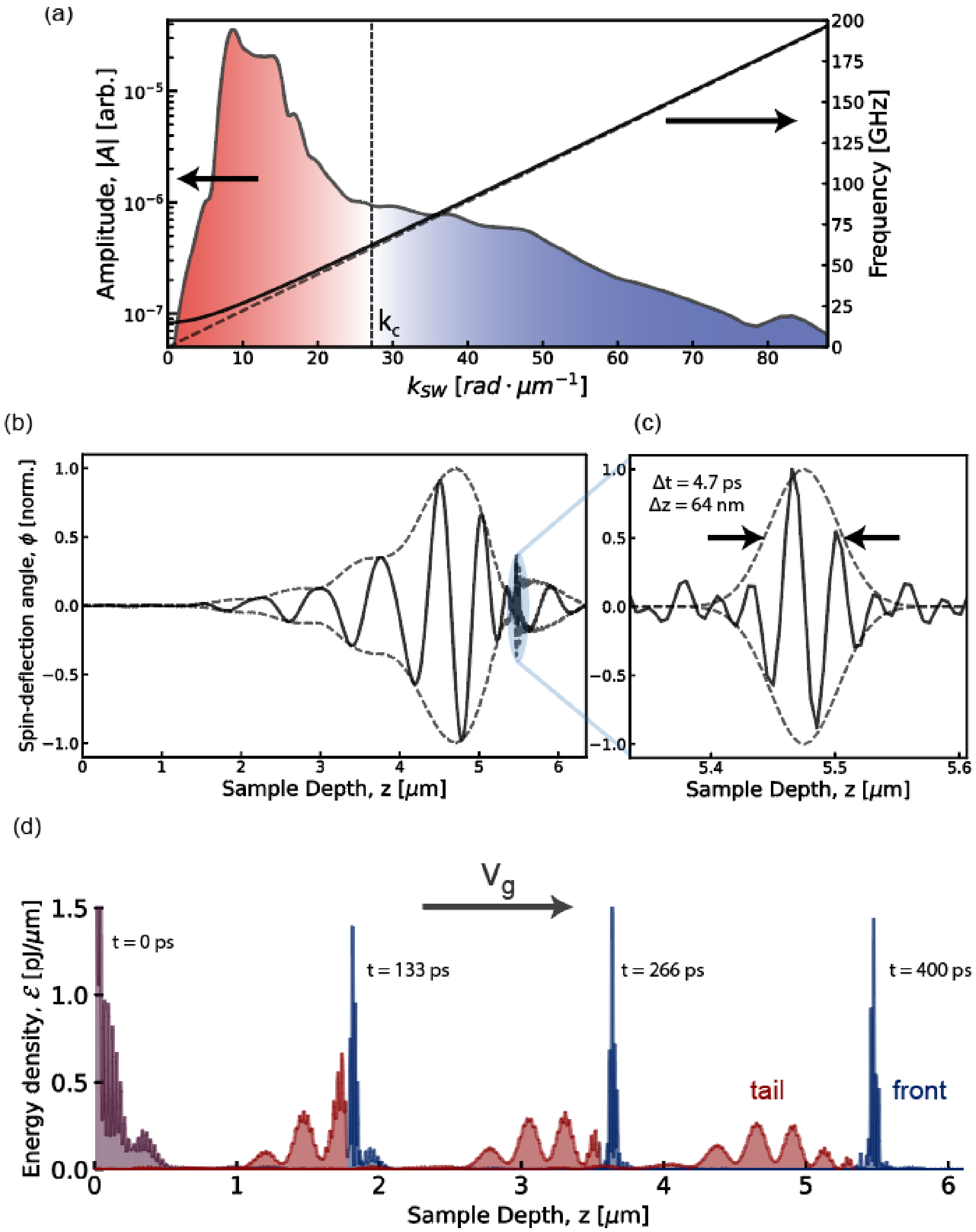

**Figure 3 | Spatio-temporal reconstruction of the spin-wave pulse.** **(a)** Reconstructed spin-wave amplitude spectrum $A$ as a function of wavenumber, $k_{sw}$, measured at the back surface of the crystal. The vertical dashed line marks the crossover wavenumber, $k_c = k_{sw}(f_c) \simeq 28\ rad \cdot \mu m^{-1}$, separating the dispersive and nearly nondispersive regimes (see Supplementary Information S7 for details). **(b)** The corresponding real-space snapshot of the spin-deflection angle, $\phi(z)$, at $t = 400$ ps after excitation (see Supplementary Information S8 for details). **(c)** Magnified view of the background-subtracted pulse-like front. The spatial profile is fitted with a Gaussian envelope with a full width at half maximum (FWHM) of 64 nm, corresponding to a pulse duration of 4.7 ps. **(d)** Reconstructed spatial distribution of the energy density $\boldsymbol{\mathcal{E}}$, calculated from the spin-deflection profiles, at successive stages of propagation. The dispersive low-frequency contribution progressively broadens and attenuates, whereas the nearly nondispersive high-frequency front retains its peak energy density over the entire propagation distance.

We next reconstruct the full spatio-temporal evolution of the pulse in terms of the spin-deflection angle $\phi(z,t)$. We Fourier transform the temporal profiles measured at the back crystal surface (Fig. 1e) and map the resulting frequency spectra onto their corresponding wavevectors $k_{\mathrm{sw}}$ using the spin-wave dispersion (Fig. 2c). The mapped spectrum is then corrected for the wavelength-dependent optical sensitivity, including the temporal broadening caused by finite probe penetration depth, to obtain the spin-wave amplitude spectrum $A(k_{sw})$ shown in Fig. 3a. Finally, we use this spectrum to reconstruct the spatial profile of the pulse, assuming a linear superposition of spin-wave modes (see Supplementary Information S7 for details).

Figure 3b shows the reconstructed spatial profile of the spin-deflection angle at $\Delta t = \Delta t_{\mathrm{i}}$, as the leading front approaches the back surface of the crystal. The profile clearly resolves the dispersive low-wavevector tail, dominated by spin-wave oscillations with a characteristic wavelength of about 0.7 µm, as well as the highly spatially confined leading front. Fig. 3c zooms in on the front, revealing a well-localized, nearly Gaussian envelope with a spatial extent below 100 nm, containing a few cycles of spin-wave oscillations. This corresponds to a temporal duration of approximately 5 ps, consistent with the measured upper bound of $\Delta\tau < 8\ \mathrm{ps}$ (Fig. 2e), where the reconstructed duration corrects for the temporal broadening introduced by the finite probe penetration depth. Remarkably, the spatio-temporal confinement of the leading front is preserved even after 400 ps of propagation, while the dispersive tail extends the overall pulse about two orders of magnitude to approximately 3 µm. Moreover, although the spectral weight $A(k_{sw})$ is concentrated at low wavevectors (Fig. 3a), with its high-wavevector components $k_{sw} > k_c \simeq 28\ \mathrm{rad} \cdot \mathrm{\mu m}^{-1}$ more than an order of magnitude weaker than its maximum, the peak amplitudes of the leading front and the extended tail differ by only a factor of a few. The high-wavevector components remain spatially overlapped because of their nearly identical group velocities. This produces a short, intense pulse-like front whose peak amplitude reflects the coherent sum of its spectral components, while its spatial and temporal extents are determined by their collective bandwidth.

The pulse-like nature of the leading front is even more clearly evidenced by its energy-density profile. Figure 3d shows spatial snapshots of the energy density calculated from the reconstructed spin-deflection profiles (see Supplementary Information S9), revealing that the high-frequency front maintains a pronounced peak energy density throughout propagation, whereas the low-frequency tail progressively disperses and attenuates. For a spin-deflection angle of ~1°, as typically observed in optomagnetic experiments[33,37], the nondispersive front is estimated to carry an energy of ~30 fJ corresponding to a peak power of ~6.6 mW (see Supplementary Information S9). This energy is comparable to the switching energies reported for nanoscale magnetization reversal in ferromagnetic and antiferromagnetic systems[39,40], highlighting the potential of ultrashort spin-wave pulses for energy-efficient magnonic and spintronic devices.

## Coherent control and spin-pulse shaping

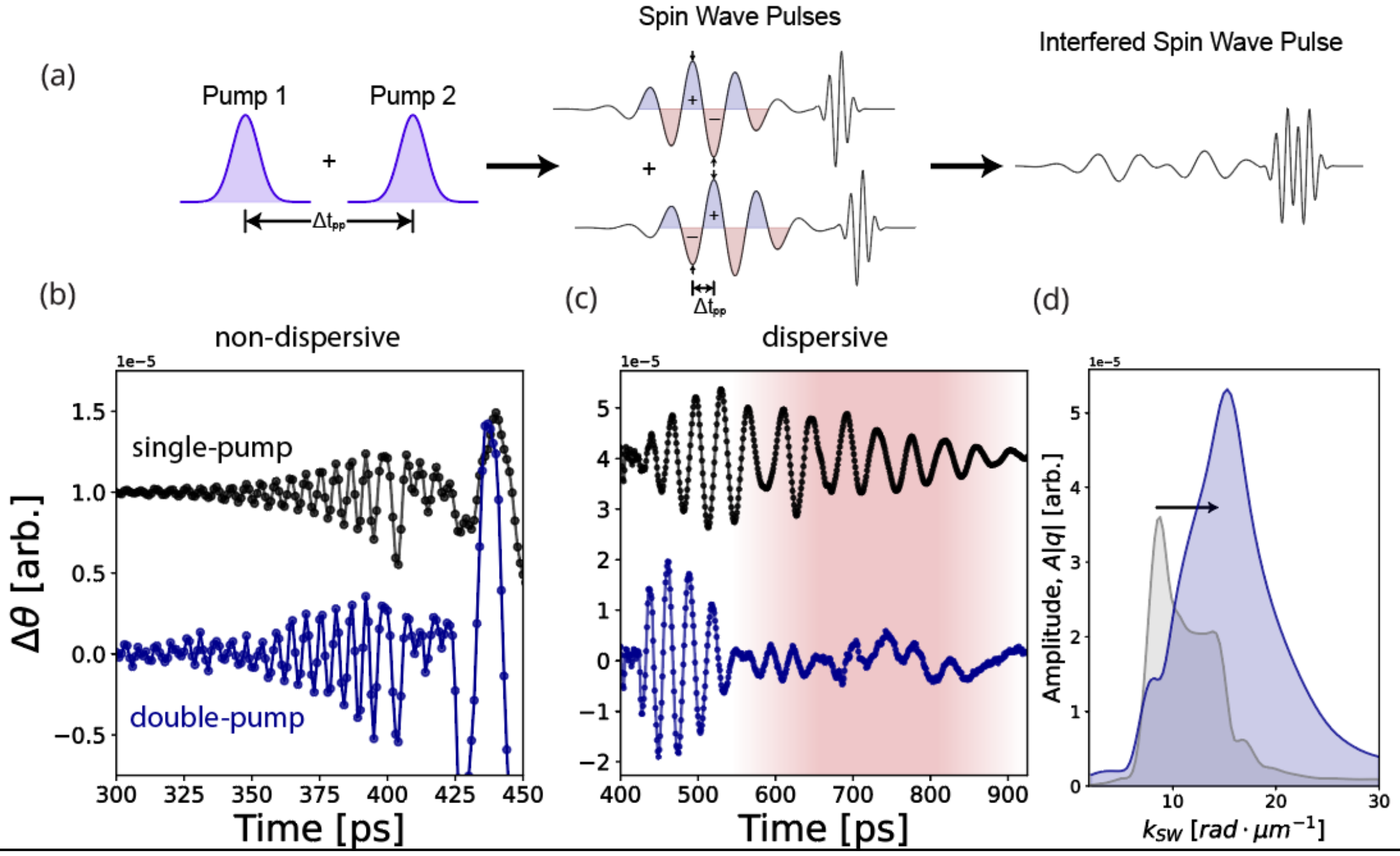

**Figure 4 | Coherent control and spin-pulse shaping.** **(a)** Conceptual sketch of spin-wave pulse shaping by double-pump excitation. Two identical optical pulses, separated by a controllable delay, $\Delta t_{\mathrm{pp}}$, generate coherent spin-wave packets whose interference suppresses selected frequency components when the delay equals half their oscillation period. **(b,c)** Time-domain MOKE rotation $\Delta\theta$ of the high-frequency, nearly nondispersive (b) and low-frequency, dispersive (c) contributions, measured at the back surface after a single pass. Single-pump (top) and double-pump (bottom) excitation are compared. The pump–pump delay, $\Delta t_{\mathrm{pp}} = 23\ ps$, is chosen to suppress the low-frequency tail, truncating its duration and enhancing the relative contribution of the nondispersive front. **(d)** Reconstructed spin-wave amplitude spectra for single-pump (grey) and double-pump (blue) excitation. The arrow indicates the redistribution of spectral amplitude from low- to high-frequency components following double-pump excitation.

The coherence of the excited spin-wave pulses enables active control of their spectral content through interference, allowing selective suppression of the dispersive contribution and a relative increase in the nondispersive, ballistic component. This concept is illustrated in Fig. 4a, where two femtosecond pump pulses separated by a controlled delay $\Delta t_{pp}$ launch coherent spin-wave pulses that subsequently interfere. Figure 4b-c compares the single- and double-pump responses for a representative delay of $\Delta t_{pp} = 23$ ps, revealing a four-fold reduction in the duration of the low-frequency dispersive tail, from 400 to less than 100 ps (Fig. 4c). The accompanying increase in spectral weight towards the nearly nondispersive regime is clearly evident in the reconstructed spin-wave amplitude spectrum $A(k_{sw})$ (Fig. 4d).

## Discussion and Outlook

Here, we demonstrate that optical excitation across the charge-transfer transition in antiferromagnetic $FeBO_3$ generates spatially localized spin excitations that propagate as coherent spin-wave pulses over distances exceeding 15 μm. The resulting wavepacket is dominated by long-wavelength modes in the dispersive regime, which rapidly lose their amplitude through dispersion, but also contains a substantial short-wavelength contribution that propagates as an ultrashort ballistic front, with a spatial extent of approximately 100 nm and a duration of less than 10 ps. Unlike ferromagnetic spin-wave solitons[11,12], which rely on nonlinear interactions to counteract dispersion, the ballistic front observed here emerges in the linear propagation regime and therefore does not require large excitation amplitudes to maintain its shape. By employing multiple laser pulses and advanced coherent-control protocols, the laser-induced approach explored here could enable the generation of even shorter and more intense spin-wave pulses, opening a route to nonlinear magnonics and wave-based computing[5,6,41] in the time domain much as femtosecond optical pulses have done in photonics[42-45].

We also anticipate that accessing the full potential of this nondispersive regime will require broadband optical excitation schemes that favor ever shorter excited spin-wave wavelengths. Plasmonic nanostructures[46,47] offer one promising route by providing subwavelength spatial confinement of the optical excitation. Another possibility is X-ray transient-grating excitation[48], which could generate spin-wave modes with well-defined wavevectors, providing direct access to selected regions of the spin-wave dispersion. Interfaces between insulating antiferromagnets and heavy metals[34,49-52] offer a further opportunity to excite high-wavevector spin waves by intense THz radiation and generate ultrashort ballistic pulses. Although recent experiments have explored this approach[53,54], the demonstrated propagation distances remain limited to approximately 100 nm, far below those achieved here.

## Materials and Methods

**Sample**. We studied a 5.4-μm-thick monocrystalline $FeBO_3$ slab grown by solution-in-melt spontaneous synthesis. $FeBO_3$ crystallizes in the form of thin plates with their surfaces parallel to the basal (001) plane, perpendicular to the crystallographic z-axis. The sample was mounted in a closed-cycle He cryostat (Montana Instruments), allowing temperature control over the range of 10–250 K with high stability.

**Time-resolved magneto-optical pump-probe set-up.** The experimental setup was based on an amplified Yb:KGW laser system (PHAROS, Light Conversion) operating at 200 kHz, with a central wavelength of 1030 nm, pulse energy of 2 mJ and pulse duration of 200 fs. A major fraction of the laser output was used to pump an optical parametric amplifier (OPA; ORPHEUS-HP, Light Conversion), providing probe pulses with tunable photon energy. These pulses were directed through a mechanical delay line and used to probe the spin dynamics in both reflection and transmission geometries. Above-bandgap excitation was achieved using 343-nm pulses generated as the third harmonic of the fundamental laser output with a commercial harmonic generator (HIRO, Light Conversion). Pump and probe pulses were focused onto the $FeBO_3$ sample (pump spot diameter, 920 μm; typical fluence, 1 $mJ/cm^2$; probe spot diameter, 80 μm). The pump-induced changes in the polarization $\theta_K$ of the reflected probe pulse were measured using an optical polarization bridge (Wollaston prism) and a pair of balanced Si photodetectors.

## Contributions

D.A. conceived the project. D.A. and A.V.K. supervised the study. M.B.S. and S.V.Y. synthesized the samples. P.K.K. and J.G. performed the experiments. B.A.I. provided the theoretical model. D.A., P.K.K. and A.V.K. wrote the original draft with feedback from all the co-authors.

## Competing interests

The authors declare no competing interests.

## Data availability

Source data for figures are publicly available at 10.5281/zenodo.14018010. All other data that support the findings of this paper are available from the corresponding authors upon request.

## Code availability

The code used to simulate the magnetic dynamics is available upon reasonable request.

## Acknowledgments

We are grateful to K. Saeedi and C. Berkhout for technical support, M. X. Na and V. Radovskaia for their help with the experimental setup, and R. Mikhaylovskiy, A. Scherbakov, D. Schick and N. Khokhlov for their interest in this work. This work is supported by the European Research Council ERC grant 101078206 ASTRAL; programme “Materials for the Quantum Age” (QuMat, registration number 024.005.006), which is part of the Gravitation programme financed by the Dutch Ministry of Education, Culture and Science (OCW); ERC grant agreement no. 101054664 (SPARTACUS); and the European Union’s Horizon 2020 Research and Innovation Program under Marie Skłodowska-Curie Grant Agreement No. 861300 (COMRAD).

Supplementary information

# Emergence of ultrashort nanoscale spin-wave fronts in antiferromagnets

P.K. Kim[1*], J. Groefsema[1], M.B. Strugatsky[2], S.V. Yagupov[2], B.A. Ivanov[1], A.V. Kimel[1] and D. Afanasiev[1*]

*[1]Radboud University, Institute for Molecules and Materials; 6525 AJ Nijmegen, Netherlands.*

*[2]Physics and Technology Institute, V.I. Vernadsky Crimean Federal University; 295007 Simferopol, Crimea.*

*Correspondence to: peter.kim@ru.nl, d.afanasiev@science.ru.nl

# S1. Magnetic structure of $FeBO_3$

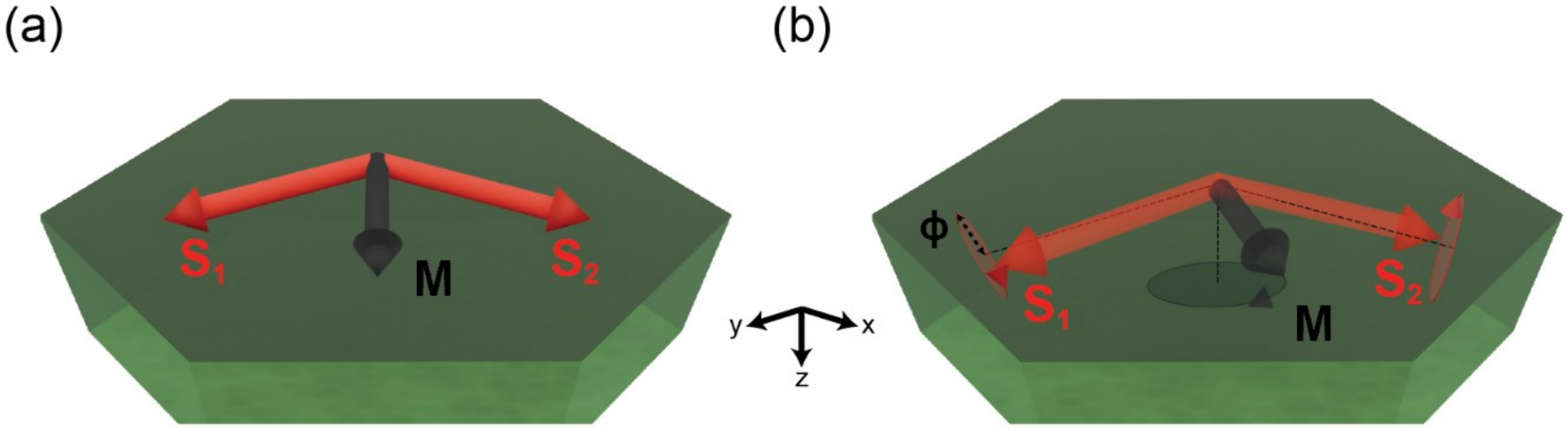

**Figure S1 | Magnetic structure of $FeBO_3$ and geometry of the quasi-ferromagnetic mode. (a)** Magnetic structure of $FeBO_3$, showing the two canted magnetic sublattices, $\mathbf{S}_1$ and $\mathbf{S}_2$, which give rise to a net magnetization lying in the sample plane. **(b)** Geometry of the quasi-ferromagnetic (q-FM) mode, illustrating the spin oscillations also predominantly within the sample plane.

# S2. Optical properties of $FeBO_3$ and spectral distribution of the optically excited spin-wave pulse

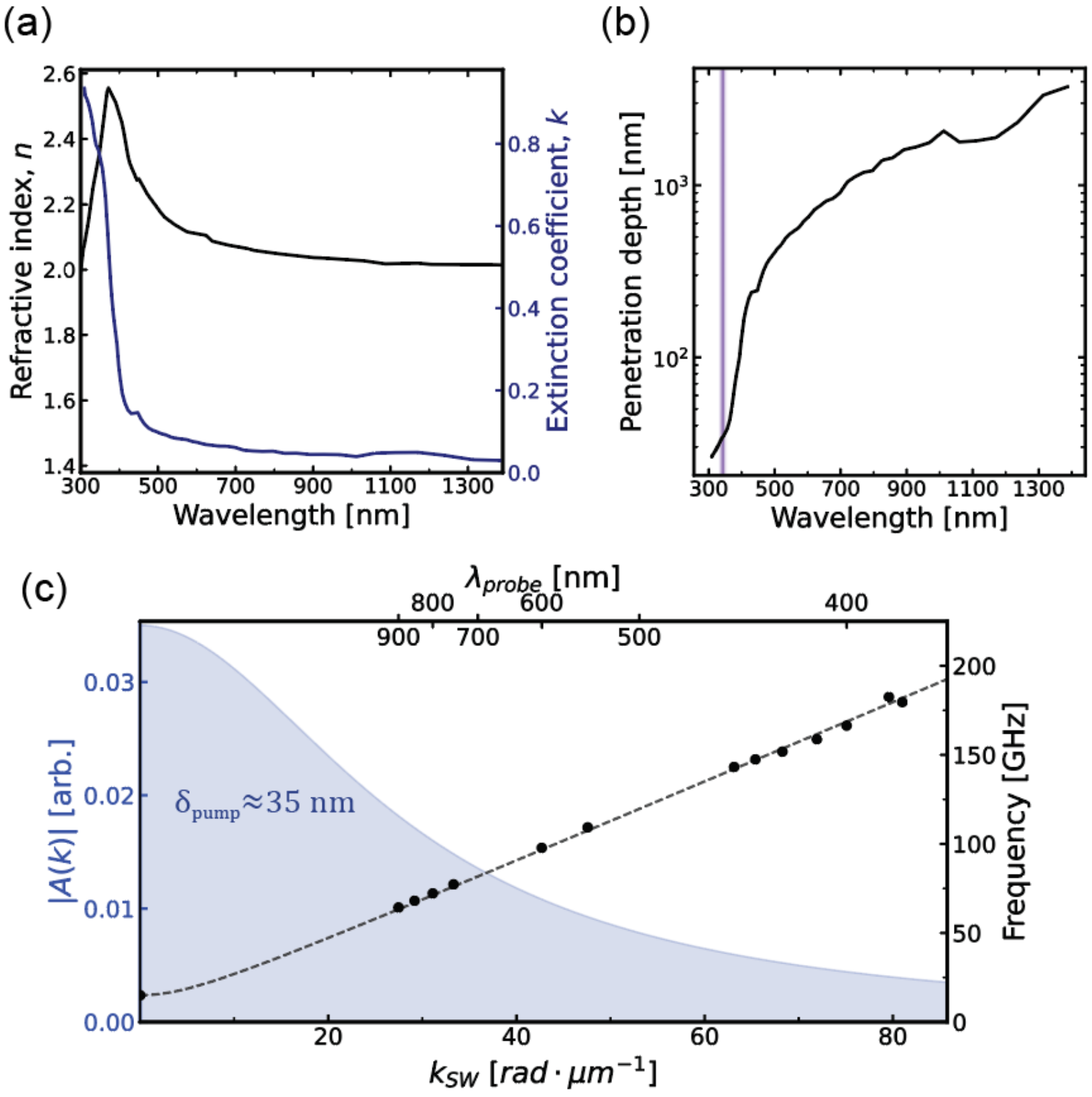

**Figure S2 | Optical properties of $FeBO_3$ and spectral distribution of the optically excited spin-wave pulse. (a)** Complex refractive index of $FeBO_3$, obtained from Ref. [1]. The real part of the refractive index $n$ is plotted against the left axis (black), and the imaginary part $k$ of the refractive index is plotted against the right axis (blue). **(b)** Optical penetration depth in $FeBO_3$. Blue vertical line indicates the pump wavelength. **(c)** Theoretical spin-wave excitation spectrum superimposed on the spin-wave dispersion of $FeBO_3$. The blue shaded area shows the expected spin-wave excitation spectral amplitude, $A(k_{sw})$, assuming that the spatial profile of the spin-wave excitation inherits the exponential decay of the absorbed pump intensity, characterized by the optical penetration depth, $\delta_{pump}$. The black symbols and dashed line show the spin-wave dispersion, providing a reference for the wavevector range over which the excitation spectral weight is distributed. Notably, the theoretical excitation spectrum extends into the nearly nondispersive, linear regime of the spin-wave dispersion.

The optical properties used in the calculation of the results in this paper were taken from the values reported in Ref. [1]. Figure S2 shows the complex refractive index (a) and the resulting optical penetration depth (b). The optical penetration depth, $\delta$, is calculated using the relation:

$$\delta = \frac{\lambda}{4\pi k} \tag{S1}$$

where $\lambda$ is the wavelength of the light and $k$ is the corresponding extinction coefficient at this wavelength. The wavelength of the pump is highlighted in Fig. S2(b), giving a penetration depth of $\delta_{pump} = 35$ nm.

To estimate the initial spin-wave excitation spectrum, we follow the approach of *Hortensius et al.*[24], assuming that the spatial profile of the optically induced spin deflection follows the absorbed pump intensity $I$, which decays according to the Beer–Lambert law:

$$I(z) = I_0 e^{-\frac{z}{\delta_{\text{pump}}}} \tag{S2}$$

where $I_0$ is the incident intensity at the sample surface and $\delta_{pump}$ is the optical penetration depth. Accordingly, the pump pulse impulsively deflects the spins by an angle $\phi$:

$$\phi(z) = \phi_0 e^{-\frac{z}{\delta_{\text{pump}}}} \tag{S3}$$

The Fourier amplitude $A(k_{\text{sw}})$ of this initial spin-deflection profile, expressed as a function of the spin-wave wavenumber $k_{\text{sw}}$, is then given by:

$$A(k_{\text{sw}}) = \frac{A_0}{1 + \left(k_{\text{sw}} \delta_{pump}\right)^2} \tag{S4}$$

where $A_0$ is the amplitude at $k_{sw} = 0$. The resulting spectrum is plotted in Fig. S2c. Its bandwidth is determined by the pump penetration depth: the short optical penetration depth in $FeBO_3$ gives rise to a broad excitation spectrum extending well into the nearly nondispersive, linear regime of the spin-wave dispersion.

# S3. Simultaneous detection of the spin and acoustic strain pulses

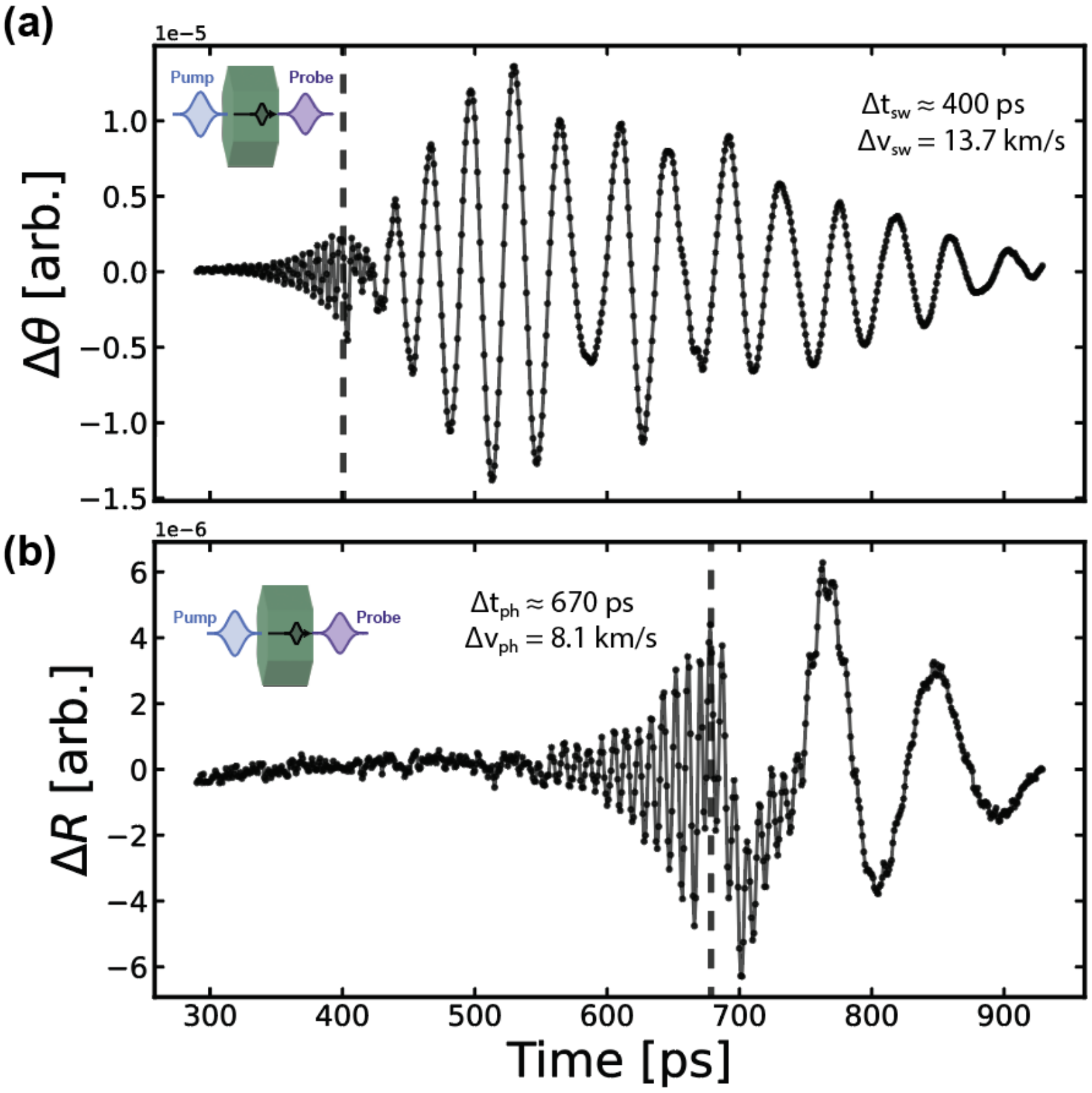

**Figure S3 | Simultaneous detection of spin and acoustic strain pulses at the back of the sample. (a)** Time-resolved MOKE signal $\Delta\theta$ measured using a probe wavelength of $\lambda_{probe}=385$ nm showing arrival of spin-wave pulse at $\Delta t_{\mathrm{sw}} \approx 400$ ps as discussed in the main text. Inset shows the corresponding experimental configurations, with the blue, purple and black pulses representing the optical pump, optical probe and propagating spin-wave pulse within the crystal, respectively. **(b)** Simultaneously measured time-resolved reflectivity signal $\Delta R$ shows no detectable spin-wave pulse at $\Delta t_{\mathrm{sw}}$ but shows a distinct strain-wave pulse arriving and reaching its maximum at $\Delta t_{\mathrm{ph}} \approx 670$ ps. For a crystal thickness of $d = 5.4\ \mu\mathrm{m}$, this arrival time corresponds to a strain-wave velocity of $v_{\mathrm{LA}} = 8.1$ km/s, consistent with previously reported values for the longitudinal (LA) sound[29,37].

# S4. Third spin echo detection and its spectrogram

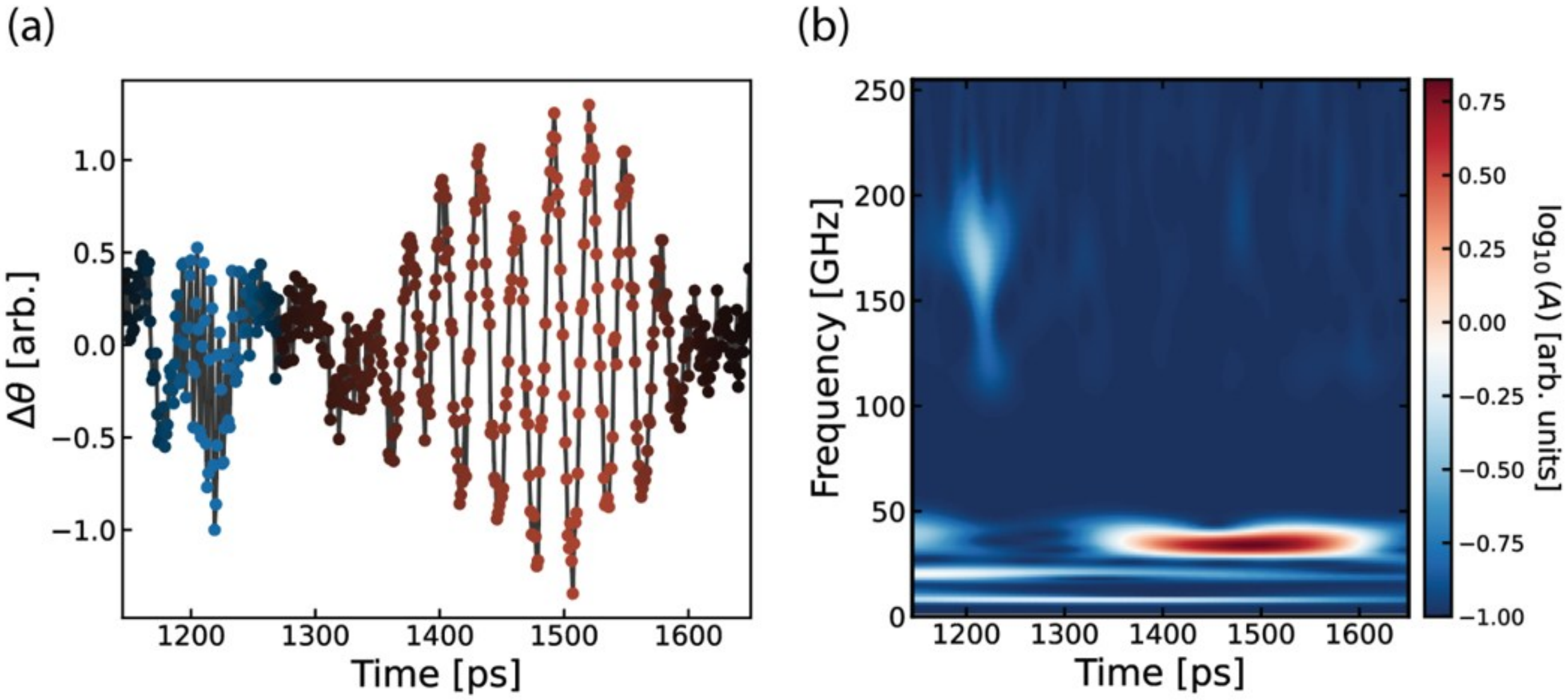

**Figure S4 | Long-distance detection of the spin-wave pulse via its third echo. (a)** Time-domain signal of the pump-induced spin waves, showing the third arrival of the spin-wave pulse at the back surface of the crystal. **(b)** Time-frequency spectrogram of the time-domain signal shown in (a).

# S5. Measuring spin-wave and acoustic dispersions in $FeBO_3$

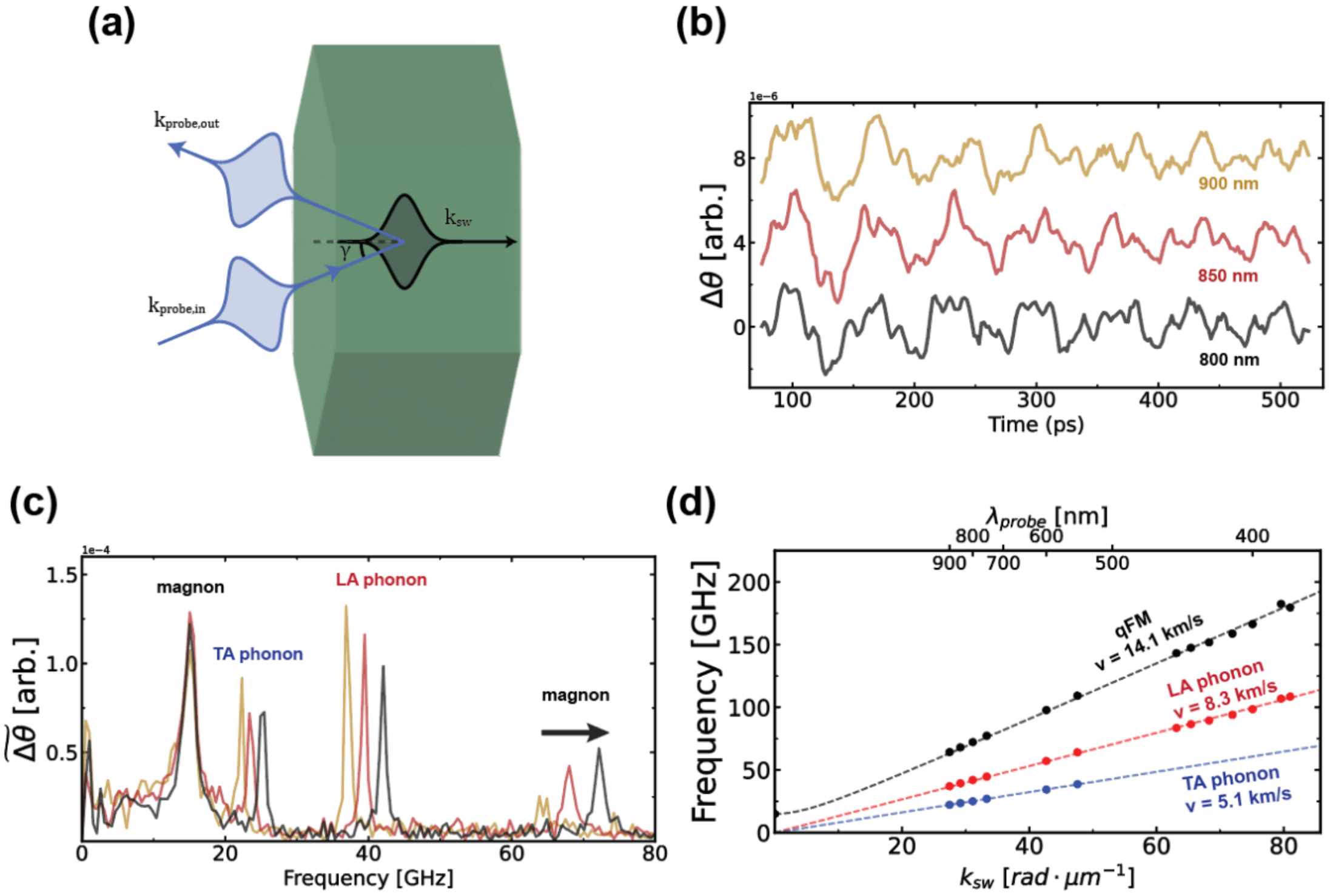

**Figure S5 | Time-resolved detection of finite-$\boldsymbol{k}$ excitations to obtain spin-wave and acoustic dispersion in $FeBO_3$. (a)** Schematic of MOKE’s reflection geometry with $\boldsymbol{k}_{sw}$, $\boldsymbol{k}_{probe,in}$, and $\boldsymbol{k}_{probe,out}$ indicating the wavevectors of the spin wave, incident probe photon and reflected probe photon, respectively. $\gamma$ is the angle of incidence of the probe. **(b)** Time-resolved probe polarization rotation $\Delta\theta$ measured at different probe wavelengths. **(c)** Corresponding Fourier spectra of the time-resolved polarization rotation signals, $\widetilde{\Delta\theta}$, shown in (b), revealing the spin-wave and acoustic modes. **(d)** Extracted spin-wave and phonon dispersions measured by time-resolved MOKE and reflectivity, respectively. The dotted lines show linear fits to the dispersions, with the corresponding mode velocities indicated.

The spin-wave dispersion was measured using time-resolved MOKE using a UV pump pulse with a photon energy of $h\nu_{\text{pump}}$ = 3.54 eV and a second probe pulse with a variable photon energy of $h\nu_{probe} = 1.38$ eV ($\lambda_{probe}$ = 900 nm) to $h\nu_{probe} = 3.44$ eV ($\lambda_{probe}$ = 360 nm). The wavevectors of the sampled spin-wave modes $\boldsymbol{k}_{sw}$ are then given, see Fig. S5a:

$$\boldsymbol{k}_{sw} = \boldsymbol{k}_{probe,in} - \boldsymbol{k}_{probe,out}, \tag{S5a}$$

$$|\boldsymbol{k}_{probe}| = \frac{2\pi\, n(\lambda_{probe})}{\lambda_{probe}}, \tag{S5b}$$

yielding the Bragg condition for *k*-selective detection of the spin-waves:

$$|\boldsymbol{k}_{sw}| = \frac{4\pi\, n(\lambda_{probe})}{\lambda_{probe}} \cos(\gamma), \tag{S6}$$

where $\gamma$ denotes the probe angle of incidence. The angle was set to $15^\circ$ in our experiments.

Time-resolved polarization rotation $\Delta\theta$ of the probe signals measured at different probe wavelengths, together with their respective Fourier spectra, are shown in Fig. S5b-c. The spectra reveal several distinct peaks, including a prominent mode at approximately 15 GHz whose frequency is independent of the probe wavelength. This mode closely matches the uniform ($k=0$) quasi-ferromagnetic (q-FM) resonance of $FeBO_3$. Plotting the frequencies of the remaining, wavevector-dependent peaks as a function of wavevector allows us to identify them as quasi-ferromagnetic (q-FM) spin-wave branches, as well as transverse-acoustic (TA) and longitudinal-acoustic (LA) phonon modes (Fig. S5d). All these branches exhibit largely linear dispersion relations, characterized by their respective propagation velocities: $v_{\text{sw}} = 14.1$ km/s, $v_{\text{LA}} = 8.3$ km/s, and $v_{\text{TA}} = 5.3$ km/s.

# S6. Time-frequency analysis of spin-wave pulse

To examine how the different frequency components of the spin-wave pulse evolve with time, we performed a time-frequency analysis of the time-resolved magneto-optical signals. This was done by first subtracting the non-oscillating background from the transient MOKE signal to isolate the spin-wave oscillations. The resulting signals were normalized to the peak amplitude of the pulse front arriving at approximately $\Delta t_1 \approx 400$ ps and $\Delta t_2 \approx 800$ ps, respectively, before applying a continuous wavelet transform (CWT) using a complex Morlet wavelet (cmor0.5-1.0) via the PyWavelets package in Python[55]. The normalization was performed to emphasize the relative time-frequency distribution rather than the absolute signal amplitude for each successive pass of the spin-wave pulse. The resulting wavelet amplitudes, $A(f,t)$, defined as the squared magnitude of the complex wavelet coefficients, were plotted as a function of time and frequency. To clearly visualize the features, the power was displayed on logarithmic scale

These plots reveal the high-frequency components arriving within a narrow time-window, forming the sharp leading edge of the spin-wave pulse, followed by an elongated low-frequency tail corresponding to the dispersive components.

# S7. Magneto-optical detection of coherent spin dynamics in the presence of optical absorption

The propagation of the probe light inside an absorbing medium with a non-uniform and time-dependent distribution of the spin oscillations, including incident and reflected wave, is described by the equation:

$$\boldsymbol{E}'' + \frac{\omega^2}{c^2}\hat{\boldsymbol{\varepsilon}}(z,t)\boldsymbol{E} = 0 \tag{S7}$$

Here $c$ is the speed of light in vacuum, $\omega$ is the angular frequency of the light-wave, and $\hat{\boldsymbol{\varepsilon}}(z,t) = \begin{pmatrix} \varepsilon_{||} & \varepsilon_a^* \\ \varepsilon_a & \varepsilon_{||} \end{pmatrix}$, $\varepsilon_{||} = \varepsilon = (\varepsilon' + i\varepsilon'')$ is the dielectric tensor and $\epsilon_a$ is the off-diagonal magneto-optical component. We assume that the unperturbed magnet has isotropic optical properties in the basal plane, such that the diagonal component $\varepsilon$ determines light propagation in the unexcited magnet. The electric field of the plane monochromatic wave is denoted by $\boldsymbol{E} = \boldsymbol{E}_\omega e^{-i\omega t}$ with $\mathbf{E} = (E_x, E_y)$.

In our case, the small amplitude spin oscillations perturb the off-diagonal term $\varepsilon_a$, which, to first order, is linear in the dynamical spin deviations from the equilibrium $\phi(z,t)$, see Fig. S1b. They are caused by either the Faraday effect ($\varepsilon_{a,F} \propto \partial\phi/\partial t$) or the Cotton-Mouton effect ($\varepsilon_{a,CM} \propto \phi$). The oscillations of the electric field in the light pulse are much faster than the spin oscillations, allowing us to use the slowly time-dependent quantity $\varepsilon_a(z,t)$ in Eq. S7.

In the geometry of our experiment, the electric field, $\boldsymbol{E}$, is linearly polarized and decomposed into two orthogonal components: $E_x$, parallel to the incident probe polarization, and $E_y$, perpendicular to it. The latter is generated by the magneto-optical response of the material due to the propagating spin wave $\varepsilon_a(z,t)$ and corresponds to the cross-polarized component of the reflected probe light.

In the absence of the off-diagonal component ($\varepsilon_a = 0$), the general solution to the homogeneous wave equation is given by a superposition of two counterpropagating waves, $E_x(z) = C_+ e^{ikz} + C_- e^{-ikz}$, where $k = k' + ik''$ is the complex optical wavevector defined by $k^2 = \omega^2(\varepsilon' + i\varepsilon'')/c^2$, with $k', k'' > 0$. The imaginary part $k''$ describes optical absorption. For a probe incident from the left surface of the sample (Fig. S5a), the incident wave is described by the solution $E_x = E_0 \propto e^{ikz} = e^{ik'z - k''z}$, propagating along +z. The counterpropagating solution $e^{-ikz} = e^{-ik'z + k''z}$ describes the reflected wave propagating along the -z direction. For a probe incident on the right surface, the nomenclature of the two solutions are reversed.

Next, considering the off-diagonal term as a perturbation, the cross-polarized reflected wave $E_y \equiv E$, which is perpendicular to the incident polarization, is obtained from the inhomogeneous wave equation:

$$E'' + \frac{\omega^2}{c^2}(\varepsilon' + i\varepsilon'')E = -\varepsilon_a(z,t)\frac{\omega^2}{c^2}E_0 \tag{S8}$$

where $E_0 \propto exp(ikz) = exp(ik'z - k''z)$. The general solution of the homogeneous equation, obtained by setting the right-hand side of Eq. S8 to zero, has the form:

$$E(z) = C_1\, exp(ikz) + C_2\, exp(-ikz), \tag{S9}$$

where $C_{1,2}$ are arbitrary constants.

The particular solution can be found by variation of these arbitrary constants. Since we are interested in the reflected cross-polarized field, we consider the backward-propagating term corresponding to $C_2$. Substituting this into Eq. S8 gives:

$$C_2{}' = -i\omega^2(\varepsilon_a/2kc^2)E_0 \exp(i2kz) \tag{S10}$$

The general solution of interest, which vanishes at $z \rightarrow +\infty$, then takes the form:

$$E(z) = \frac{i\omega^2}{2kc^2} e^{-ikz} \int_z^{\infty} dz^{'\varepsilon_a}(z^{'}, t) E_0\, e^{2ikz^{'}}. \tag{S11}$$

Further, we will choose the simple form for $\varepsilon_a \equiv \varepsilon_a(z,t) = \alpha\phi(z,t)$, where $\alpha$ is a proportionality parameter determining the strength of the magneto-optical signal.

For small polarization rotations, the magneto-optical Kerr (MOKE) rotation angle, $\theta_K$, is approximately given by the ratio of the cross-polarized to co-polarized reflected electric-field components. Evaluating the reflected field at the sample surface, $z = 0$, therefore gives:

$$\theta_K(t) = E_y(t, z = 0)/E_x(t, z = 0) \equiv E(t, z = 0)/E_0(t, z = 0), \tag{S12}$$

This yields

$$\theta_K(t) = +i \frac{\omega^2}{2kc^2} \int_0^{+\infty} \epsilon_a(z', t)\, e^{2ikz'}\, dz' \tag{S13a}$$

$$\theta_K(t) = +i \frac{\omega^2}{2kc^2} \int_0^{+\infty} \alpha\phi(z', t)\, e^{2ikz'}\, dz' \tag{S13b}$$

In Reference [24], the dynamics of the spin-deflection angle $\phi(z,t)$, induced by above-bandgap charge-transfer excitation, were described as a superposition of spin-wave modes:

$$\phi(z \geq 0, t) \propto \int_0^{+\infty} A(q) \cos[qz] \cos[\omega(q)t]\, dq, \tag{S14}$$

where $\omega(q)$ is the spin-wave frequency at wavevector $q$, determined by the spin-wave dispersion, and $A(q)$ is the amplitude of the corresponding spectral component of the laser-excited spin-wave packet.

Then, assuming $A(q)$ is real, the MOKE rotation can be expressed as:

$$\theta_K(t) \propto \int_{-\infty}^{+\infty} A(q) \cos[\omega(q)t]\, K(q) dq \tag{S15}$$

where $K(q)$ is the optical sensitivity function defined as:

$$K(q) = +i \frac{\alpha\omega^2}{2kc^2} \int_0^{+\infty} \cos(qz)\, e^{2ikz}\, dz. \tag{S16}$$

Writing the complex wavevector as $k = k' + ik''$, this integral evaluates to:

$$K(q) = \, i \frac{\alpha\omega^2}{4kc^2} \left[\frac{1}{2k'' - 2ik' - iq} + \frac{1}{2k'' - 2ik' + iq}\right] \tag{S17}$$

For positive spin-wave wavevectors, the second term has a maximum near:

$$q_m = 2k' \tag{S18}$$

This is the momentum transfer associated with the probe light in the reflection geometry. The sensitivity is therefore largest for spin-wave components satisfying this condition. The finite optical absorption, described by $k''$, broadens this wavevector selectivity. In particular, the resonant contribution has the form

$$|K(q)| \propto \frac{1}{\sqrt{(2k'')^2 + (q - q_m)^2}} \tag{S19}$$

near the positive $q$ maximum. Thus, the characteristic wavevector width is:

$$\Delta q = 2k'' = \frac{2}{\delta_{probe}} \tag{S20}$$

where $\delta_{probe} = \frac{1}{k''}$ is the optical intensity penetration depth. The precise width depends on whether it is defined from the amplitude or intensity profile.

Figure S6a shows the time-frequency spectrogram of the experimentally measured magneto-optical signal, obtained by probing the spin-wave packet at 385 nm, where the probe light is strongly absorbed. It reveals the temporal evolution of the spectral amplitudes $A(\mathrm{f,t})$ of the spin-wave components, clearly resolving both the high-frequency front and the low-frequency tail. Figure S6b shows the simulated magneto-optical response, obtained by applying a continuous wavelet transform to the reconstructed spin-wave pulse using the optical sensitivity function derived above. The simulation reproduces the main features of the experimental spectrogram, capturing the temporal and spectral characteristics of both the high-frequency front and the dispersive low-frequency tail.

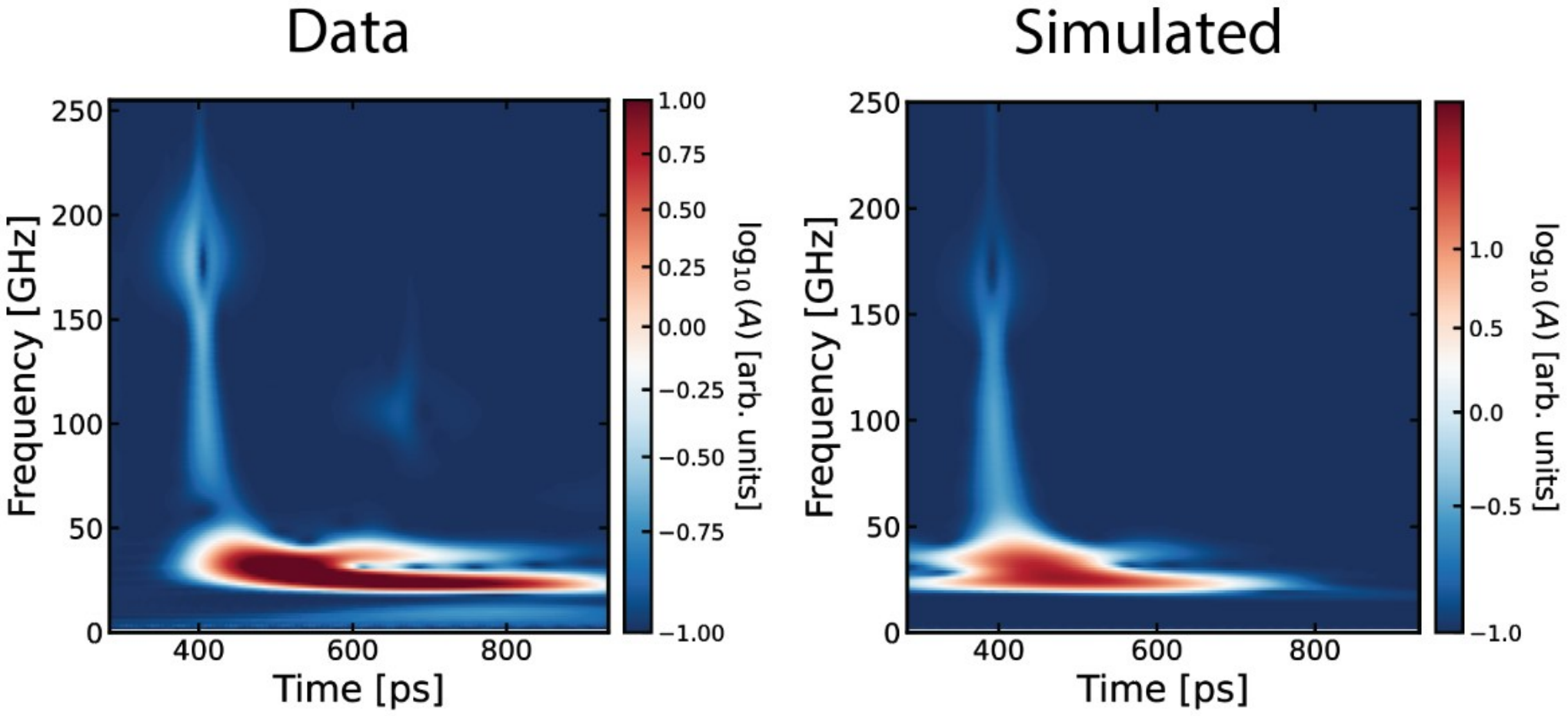

**Figure S6 | Time-frequency evolution of the spectral amplitude of the experimental and simulated magneto-optical signals. (a)** Spectral amplitude of the magneto-optical signal measured at the back surface of the crystal, plotted as a function of time and frequency. **(b)** Simulated spectral amplitude obtained by applying a continuous wavelet transform to the reconstructed spin-wave pulse.

# S8. Reconstruction of spin-wave pulse in reciprocal-space

The time-dependent magneto-optical signal contains contributions from spin-wave modes with different wavevectors. Each mode oscillates at its eigenfrequency, $\omega(q)$, and contributes to the measured Kerr rotation with a weight determined by the optical sensitivity function. The wavevector-dependent amplitude $A(q)$, which describes the spectral distribution of the excited spin-wave packet, can therefore be reconstructed by Fourier transforming the measured signal to separate the contributions at different frequencies and using the known spin-wave dispersion to map these frequencies onto their corresponding wavevectors.

To reconstruct the wavevector-dependent amplitude $A(q)$, we consider the Fourier transform of the measured Kerr rotation, $\tilde{\theta}_K(\omega) = \mathcal{F}\,[\theta_K(t)]$, from the time domain to the frequency domain:

$$\tilde{\theta}_K(\omega) = \int_{-\infty}^{+\infty} \theta_K(t) e^{-i\omega t} dt$$

The measured signal can also be expressed as a superposition of spin-wave modes, each oscillating at its eigenfrequency $\omega_q$ and weighted by the optical detection sensitivity:

$$\tilde{\theta}_K(\omega) \propto \int_{-\infty}^{+\infty} A(q) \mathcal{F}[\cos(\omega_q t)]\, K(q)\, dq$$

Using the Fourier transform of the cosine,

$$\mathcal{F}[\cos(\omega_q t)] = [\pi(\delta(\omega - \omega_q) + \delta(\omega + \omega_q))]$$

we obtain

$$\tilde{\theta}_K(\omega) \propto \int_{-\infty}^{+\infty} A(q)\, [\pi(\delta(\omega - \omega_q) + \delta(\omega + \omega_q))]\, K(q)\, dq.$$

For positive frequencies, only the first delta-function term contributes. The delta function selects the wavevector $q_\omega$ whose spin-wave eigenfrequency matches the Fourier frequency, $q = \omega_q$. Applying the change-of-variable identity:

$$\delta(q - q_\omega) = \delta(\omega - \omega_q) \left|\frac{d\omega}{dq}\right|_{q=q_\omega}$$

we arrive at:

$$\tilde{\theta}_K(\omega_q) \propto \pi \frac{A(q)K(q)}{\left|\dfrac{d\omega}{dq}\right|},$$

Rearranging this expression gives the spin-wave amplitude:

$$A(q) \propto \frac{1}{\pi K(q)} \cdot \frac{d\omega}{dq} \cdot \tilde{\theta}_K(\omega_q)$$

This expression provides the reciprocal-space reconstruction directly from the measured Kerr signal. The measured Fourier amplitude is first mapped onto wavevector using the spin-wave dispersion and then corrected for the optical sensitivity at that wavevector. The factor $\frac{d\omega}{dq}$, which is the magnitude of the spin-wave group velocity, accounts for the conversion between frequency and wavevector intervals. The resulting $A(q)$ therefore represents the spin-wave spectral amplitude corrected for the wavevector-dependent efficiency of magneto-optical detection.

The reconstructed spectrum $A(q)$ can be used to directly reconstruct the spatial and temporal evolution of the spin-wave packet using:

$$\phi(z \geq 0, t) \propto \int_0^{+\infty} A(q) \cos(qz) \cos(\omega(q)t)\, dq$$

This reconstruction provides the spatially and temporally resolved spin dynamics underlying the measured magneto-optical response.

# S9. Energy density of reconstructed spin-wave pulse

To quantify the spatial distribution of energy within the reconstructed spin-wave pulse, we calculate the effective energy density associated with the spin-wave field $\phi(z, t)$. Within the linear continuum description of the spin-wave dynamics, the energy density (per unit length) is given by the quadratic Hamiltonian density

$$\mathcal{E}(z, t) = \frac{AS}{v_0^2}\left[\left(\frac{\partial \phi}{\partial t}\right)^2 + v_0^2\left(\frac{\partial \phi}{\partial z}\right)^2 + \omega_0^2 \phi^2\right] \tag{S21}$$

where $A$ is the exchange stiffness of $FeBO_3$, $S$ is the spot-size (area) of the photoexcited region, $v_0$ is the spin-wave limiting velocity and $\omega_0$ is the spin-wave gap frequency. The three terms correspond to the kinetic, exchange, and gap contributions to the energy density, respectively.

The energy density is evaluated numerically from the reconstructed spin-wave profile $\phi(z, t)$ using $v_0 = 13.7 \text{ km/s}$ and $\omega_0 = 2\pi f_0$, where $f_0 = 15 \text{ GHz}$. The temporal and spatial derivatives are computed numerically using the reconstructed spin-deflection field.

To estimate the power of the spin-wave pulse, we normalize the maximum spin deflection at $\Delta t = 400 \text{ ps}$ to $1°$, taking this as a representative amplitude for pump-probe magneto-optical experiments. The energy contained within the ballistic head (front) is obtained by integrating the calculated energy density over the spatial interval spanning its full width at half maximum (FWHM):

$$E_{head} = \int_{head} \mathcal{E}(z, t = 400\ ps)dz. \tag{S22}$$

We estimate the corresponding average power as:

$$P = \frac{E_{head}}{\Delta t_{head}} \tag{S23}$$

where $E_{head} \approx 30 \text{ fJ}$, $\Delta t_{head} = \frac{\Delta z_{head}}{v_g} \approx 4.7 \text{ ps}$ is the time for the pulse head to traverse its spatial extent, $\Delta z_{head} \approx 64 \text{ nm}$, and $v_g \simeq v_0 = 13.7 \text{ km/s}$ is the group velocity of the high-frequency components forming the ballistic front. For the exchange stiffness, we use $A = 4.4 \times 10^{-7} \ \frac{\text{erg}}{\text{cm}}$, reported[36] for $YFeO_3$ as an order-of-magnitude estimate for $FeBO_3$. We take $S$ to be the spot-size of our pump which has a beam diameter of $\sim 920 \ \mu\text{m}$. This yields an estimated power of $P_{head} \approx 6.6 \text{ mW}$ for the ballistic head of the spin-wave pulse.